# Multiscale Magnetometry Reveals Ferrimagnetism in Single-Crystalline Flakes of a Two-Dimensional Metal–Organic Framework

Haozhou Sun[1,2], Cunquan Li[3], Naizhou Wang[2,3,*], Lei Sun[1,2,3,*]

[1]Department of Chemistry, School of Science and Research Center for Industries of the Future, Westlake University, Hangzhou 310030, Zhejiang Province, China

[2]Institute of Natural Sciences, Westlake Institute for Advanced Study, Hangzhou 310024, Zhejiang Province, China

[3]Department of Physics, School of Science and Research Center for Industries of the Future, Westlake University, Hangzhou 310030, Zhejiang Province, China

[*]Email: sunlei@westlake.edu.cn; wangnaizhou@westlake.edu.cn

**ABSTRACT:** Two-dimensional (2D) magnets provide a platform for exploring low-dimensional magnetism and developing spintronic devices, yet their chemical diversity and tunability remain limited. Metal–organic frameworks (MOFs) offer a bottom-up approach to tailor magnetic interactions through the selection of metal nodes and the rational design of organic ligands. Despite progress in demonstrating magnetic order in 2D MOFs, spatially resolved investigations of their magnetism remain scarce. Here, we establish ferrimagnetism in single-crystalline flakes of a layered MOF, $[N(CH_3)_4]_2[Fe_2CA_3]$ ($H_2CA$ = chloranilic acid), through multiscale magnetometry. Superconducting quantum interference device (SQUID) magnetometry of an ensemble of oriented crystals reveals pronounced easy-axis magnetic anisotropy. Reflective magnetic circular dichroism (RMCD) microscopy confirms magnetic ordering in an individual mechanically exfoliated flake and identifies a higher magnetic ordering temperature than that observed for the ensemble. Scanning nitrogen-vacancy microscopy (SNVM) further resolves spatially inhomogeneous magnetization reversal at the nanoscale, suggesting enhanced coercivity near the flake edges. These findings connect ensemble magnetic properties with local magnetization reversal in a 2D ferrimagnetic MOF, highlighting the potential of 2D MOFs as a chemically tunable platform for exploring low-dimensional magnetism and van der Waals spintronics.

The Mermin-Wagner theorem states that, at finite temperatures, an ideal two-dimensional (2D) system with short-range interactions and continuous spin rotational symmetry cannot develop spontaneous long-range magnetic order.[1] Consequently, stable magnetism in atomically thin layers was long regarded as difficult to realize. In recent years, however, this view has been progressively revised. Theoretically, when a system possesses sufficiently strong magnetic anisotropy,[2] often arising from spin-orbit coupling,[3] continuous spin rotational symmetry can be broken, thereby suppressing low-energy spin fluctuations, while sufficiently long-range interactions[4] can also stabilize 2D magnetic order by falling outside the short-range-interaction condition of the Mermin-Wagner theorem. Experimentally, van der Waals (vdW) magnets e.g. $CrI_3$ and $Fe_3GeTe_2$ have been successfully exfoliated down to the monolayer limit and magnetically characterized.[5,6] Such materials feature strong intralayer bonding and weak interlayer vdW interactions, which not only facilitate the exfoliation of atomically thin layers but also allow magnetic order to be maintained, providing an important platform for the study of low-dimensional magnetism.[7–9]

Despite the rapid development in 2D magnetism, existing 2D magnets are primarily inorganic materials,[10–14] whose compositions and structures offer limited chemical tunability, hindering the precise modulation of lattice and magnetic coupling. Meanwhile, although theoretical models based on 2D lattices, such as Lieb, kagome, and honeycomb lattices, predict rich magnetism, they pose strict requirements to the magnetic coupling among spin centers, so establishing a specific lattice does not guarantee the predicted magnetic state.[15–18] New material systems with greater design flexibility are therefore highly desirable to bridge the gap between theoretical predictions and experimental realization.

To this end, 2D metal–organic frameworks (MOFs) offer unprecedented opportunities for designing new 2D magnets and investigating the low-dimensional magnetism, owing to their highly tunable crystal structures, chemical compositions, and pore environments.[19–24] Their spin centers, magnetic exchange pathways, and magnetic anisotropy can be fine-tuned at the molecular scale by rational selection of metal nodes and organic ligands as well as post-synthetic redox modulation of these constituents.[21,25–31] Experimentally, antiferromagnetic order has been observed in thin flakes of $Fe(5\text{-chlorobenzimidazole})_2$,[21] and ferrimagnetic order has been unveiled by X-ray magnetic circular dichroism in monolayer $Fe_2(9,10\text{-dicyanoanthracene})_3$ and Ni(tetracyanoethylene) on Au(111).[19,32] A related surface-grown Co–radical 2D MOF exhibits local spin excitations, with competing magnetic interactions suggested by calculations.[33] Nonetheless, these ensemble measurements leave the spatial heterogeneity of magnetization reversal unresolved, limiting the understanding of local switching behavior that underpins information storage and spintronic applications of 2D magnets.[34,35]

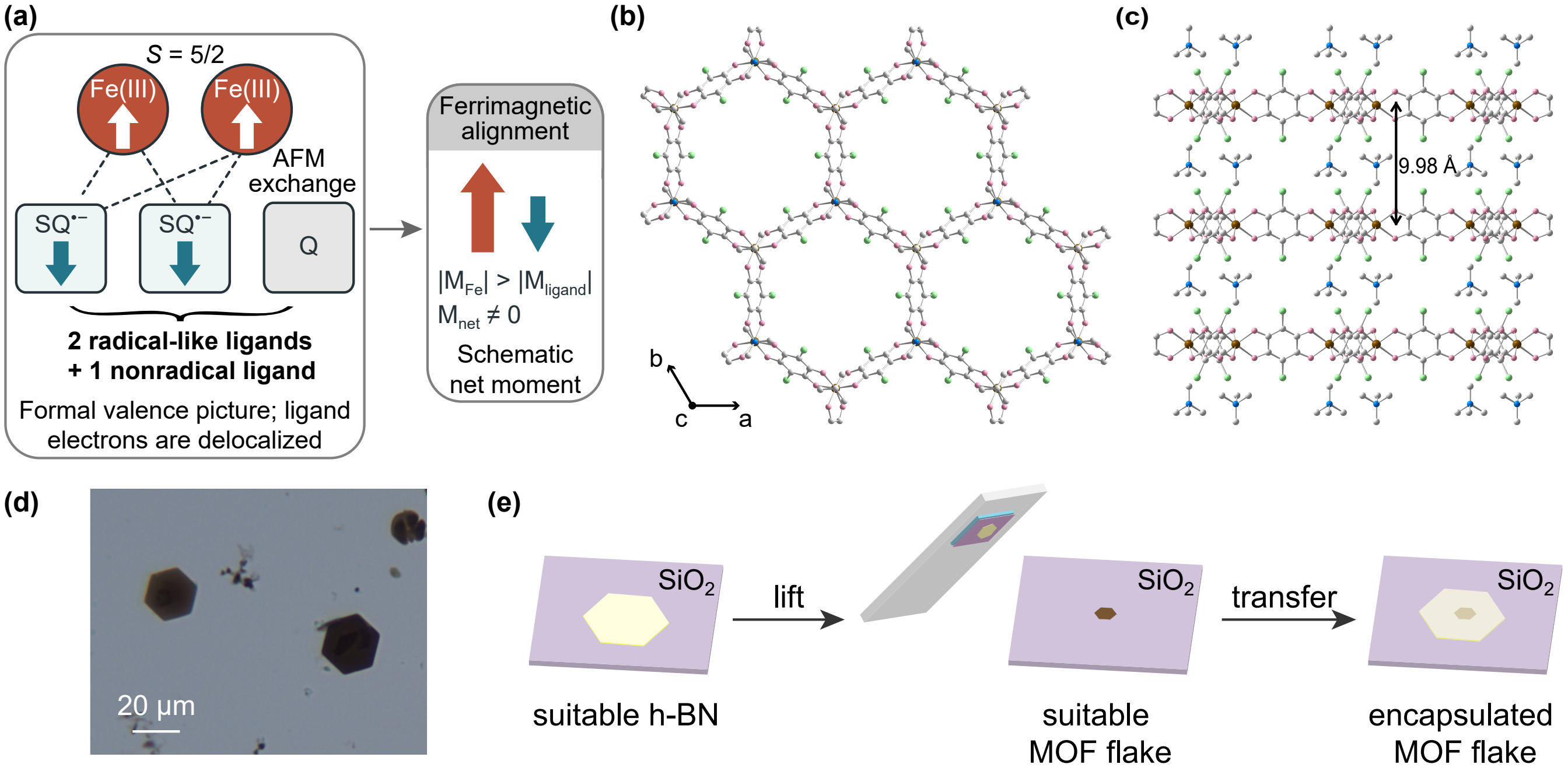

**Figure 1. (a)** Schematic illustration of ferrimagnetic ordering in FeCA. High spin $Fe^{3+}$ centers ($S = 5/2$) are antiferromagnetically (AFM) coupled to ligand-based radical spins ($S = 1/2$). The unequal Fe and ligand spin contributions produce a nonzero net magnetic moment. The depicted $Q/SQ^{\cdot-}$ distribution represents the approximate formal valence composition; ligand electrons are delocalized, and the drawing does not imply fixed ligand site ordering. **(b, c)** Crystal structure of FeCA viewed **(b)** along and **(c)** perpendicular to the crystallographic $c$ axis. Brown, pink, blue, green, and gray spheres represent Fe, O, N, Cl, and C atoms, respectively. Solvent molecules and H atoms are omitted for clarity. **(d)** Optical micrograph of FeCA crystals. **(e)** Schematic illustration of the dry-transfer process used to encapsulate a FeCA flake with h-BN.

Herein, we investigate a representative ferrimagnetic 2D MOF, $[N(CH_3)_4]_2[Fe_2CA_3]$ (abbreviated as FeCA; $H_2CA$ = chloranilic acid)[36], across various length scales combining superconducting quantum interference device (SQUID) magnetometry, reflective magnetic circular dichroism (RMCD) microscopy, and scanning nitrogen-vacancy microscopy (SNVM). SQUID magnetometry reveals pronounced easy-axis magnetic anisotropy; RMCD microscopy identifies a higher magnetic ordering temperature in an individual single-crystalline flake than that measured in bulk samples; SNVM resolves spatially inhomogeneous magnetic switching at the nanoscale, suggesting enhanced coercivity at the edges relative to the interior. To the best of our knowledge, this work provides the first microscopic imaging of ferrimagnetic order in a single-crystalline 2D MOF flake. Together, these measurements establish a multiscale approach to probing magnetic order in 2D MOFs, while highlighting their promise for exploring low-dimensional magnetism and their viability as candidate materials for spintronic devices.

## Results and Discussions

### Synthesis and Thin-Flake Preparation

FeCA exhibits a layered structure with dual-lattice geometry: within the 2D anionic planes, iron centers are arranged in a honeycomb motif, whereas the chloranilate ligands adopt a kagome-like alignment (Figure 1b).[36] Antiferromagnetic coupling between $Fe^{3+}$ centers ($S = 5/2$) and partially reduced organic radical linkers ($S = 1/2$; Figure 1a) gives rise to ferrimagnetic order with Curie temperature of approximately 25 K observed for powder samples.[37] Full reduction of the ligand improves Curie temperature to approximately 87 K (Figure S1). Related iron-quinoid frameworks exhibit similar enhancement of the magnetic ordering temperature upon ligand-centered reduction, highlighting the chemical tunability of this material family.[38,39] The anionic sheets are interspaced by $[N(CH_3)_4]^+$ cations, yielding a large interlayer distance of 9.98 Å (Figure 1b,c). Such a wide spacing, together with the counter-cations, limits the interlayer magnetic coupling, suggesting that the magnetic behavior in FeCA is predominantly governed by intralayer exchange interactions. This layered architecture facilitates the mechanical exfoliation of bulk crystals into thin flakes, which can be dry-transferred under oxygen- and solvent-free conditions to fabricate single-flake devices.[37] Overall, FeCA provides a promising platform for investigating magnetic order in the single-crystalline flakes.

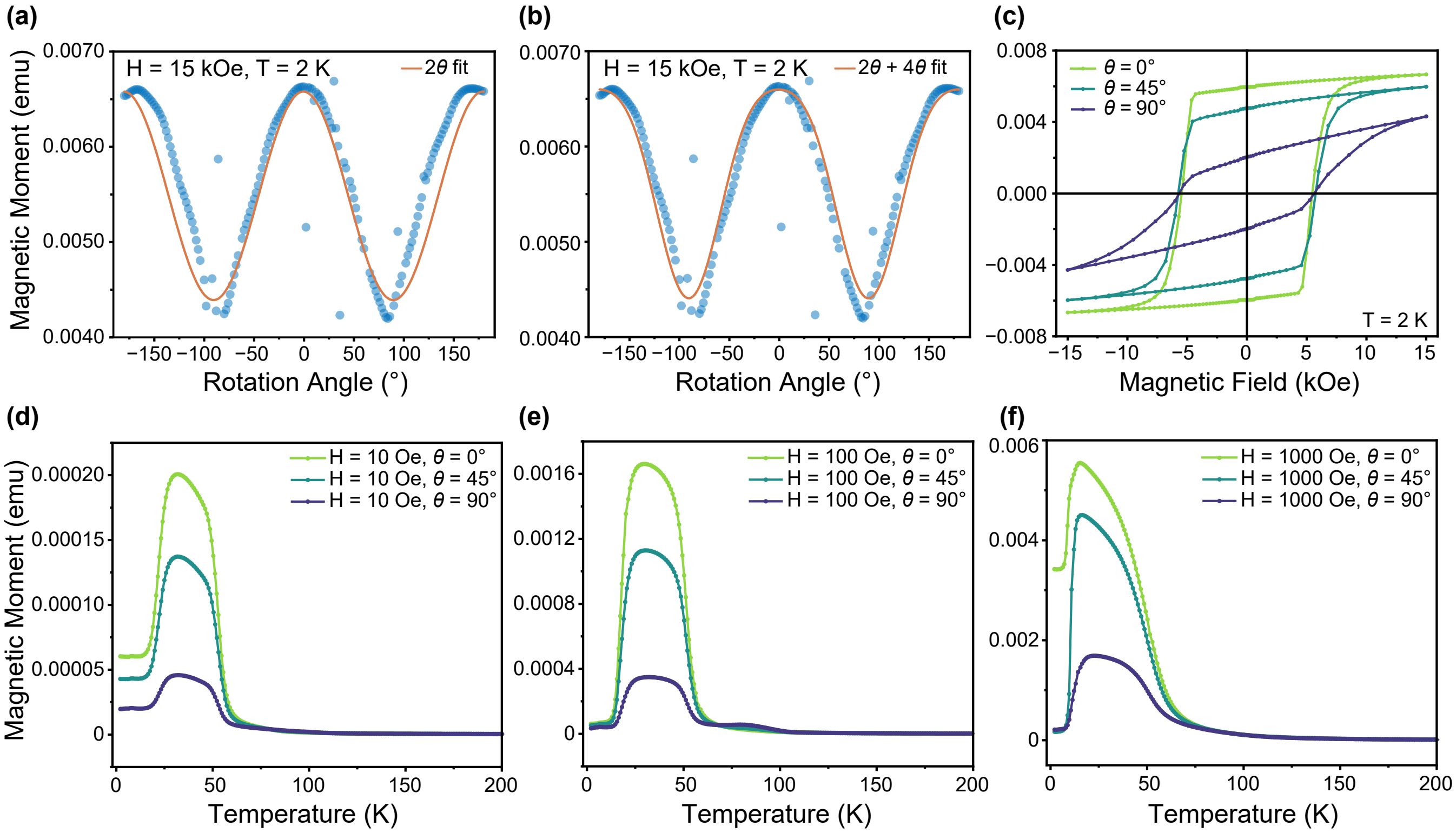

**Figure 2.** **(a,b)** Angular dependence of the magnetic moment measured over a rotation range of −180° to 180°. Red solid lines represent fits including only the second harmonic ($2\theta$) in **(a)** and both the second and fourth harmonics ($2\theta+4\theta$) in **(b)**. **(c)** Magnetic hysteresis loops measured at $\theta$ = 0°,45°, and 90°. **(d-f)** Temperature dependence of the magnetic moment at $\theta$ = 0°,45°, and 90° under applied magnetic fields of **(d)** 10 Oe, **(e)** 100 Oe, and **(f)** 1000 Oe.

We synthesized FeCA under an inert atmosphere following the literature method.[36] The resulting hexagonal crystals (Figure 1d) showed a powder X-ray diffraction (PXRD) pattern consistent with the simulated pattern (Figure S2a). Thin flakes were obtained by mechanical exfoliation with tape.[37] Because FeCA is highly sensitive to water and oxygen, large, flat flakes were selected and encapsulated with hexagonal boron nitride (h-BN) protective layers via dry transfer for subsequent measurements (Figure 1e, S3).[37,40] Despite the h-BN capping, the flakes remained susceptible to degradation after prolonged air exposure or cryogenic cycling. In particular, the Raman band near 1600 $cm^{-1}$, assigned to the quinone form of the ligand, increases in intensity after cryogenic cycling (Figure S2b), consistent with partial oxidation. Therefore, to limit its effect on the subsequent experiments, air exposure was minimized and each sample underwent only one complete cryogenic measurement cycle.

## Bulk Magnetometry of Oriented Crystals: SQUID

Previous studies established a pronounced magnetization easy axis perpendicular to the layers of FeCA through field-dependent magnetization and hysteresis measurements with the applied magnetic field being parallel, 45°, or perpendicular to the layers.[36] The uniaxial anisotropy constants were estimated based on magnetization saturation within the hard plane. However, these studies lack continuous angle-dependent measurements that are essential for determining the symmetry of the magnetic response beyond these selected orientations. We therefore performed rotation measurements under high fields to resolve the angle dependence of magnetization in FeCA.

We initially performed SQUID magnetometry on an individual FeCA crystal, but its magnetic moment could not be resolved from the diamagnetic background (Figure S4). To enhance the signal intensity, we aligned several tens of FeCA single crystals (each with lateral dimensions exceeding 100 μm) on a 3 mm × 3 mm sapphire substrate with their 2D sheets parallel to the substrate. The crystals were then covered with poly-propylene carbonate (PPC) for protection (Figure S5). This oriented assembly enabled the subsequent SQUID measurements, including temperature-dependent magnetic moment measurements at various applied fields (10, 100, and 1000 Oe) and crystallographic orientations ($\theta = 0°$, 45°, and 90°), which were used to determine the magnetic ordering temperature.

First, angle-dependent measurements were performed at a constant temperature of $T = 2$ K and an applied magnetic field of $H = 15000$ Oe to acquire the field-projected magnetic moments as the sample was rotated. The relatively high field was selected to reduce the potential influence of low-field domain processes on the angular response. The angles 0° and ±180° were defined as corresponding to $H \parallel c$, and ±90° to $H \parallel ab$. As shown in Figure 2a and 2b, a few anomalous points deviate from the overall trend. Possible contributions include sample centering correction, instrument transient response, or magnetic domain switching,[41,42] although the exact origin cannot be determined from the present data.

Over the full 360° rotation, the magnetic moment curve exhibits an approximately 180°-periodic response (Figure 2a,b). It reaches maximum near 0° and ±180°, corresponding to the $H \parallel c$, and minimum near ±90°, corresponding to the $H \parallel ab$. To quantitatively describe the angular dependence, the data were fitted with a combination of twofold and fourfold angular harmonics (Figure 2b):

$$M(\theta) = M_0 + A_2 \cos[2(\theta - \theta_0)] + A_4 \cos[4(\theta - \theta_0)]$$

where $M_0$ is the angle-independent offset, $A_2$ and $A_4$ are the amplitudes of the twofold and fourfold components, respectively, and $\theta_0$ is the angular offset. The fitted values are $M_0 = 0.0057$ emu, $A_2 = 0.0011$ emu, $A_4 = -0.00018$ emu, and $\theta_0 = -0.67°$.

The angle dependence is dominated by the twofold component, consistent with pronounced uniaxial anisotropy. Although small, the fourfold component improves the fit (Figure 2a,b) and may reflect a higher-order angular response or nonideal magnetization processes.[43,44] The fitted magnetic moments are $M(H \parallel c) \approx 0.0066$ emu and $M(H \parallel ab) \approx 0.0044$ emu, yielding a ratio of approximately 1.5. The stronger response for $H \parallel c$ supports the assignment of the crystallographic $c$ axis as the magnetic easy axis. Because these measurements were performed on an ensemble of oriented crystals rather than an individual crystal, the observed fitting discrepancy is likely a manifestation of this ensemble effect and does not reflect an intrinsic deviation of the sample.

Magnetic hysteresis was measured at $T = 2$ K and $\theta = 0°$, 45°, and 90° with respect to the crystallographic $c$ axis (Figure 2c). When $\theta = 0°$ ($H \parallel c$), the hysteresis is relatively square, with remanent magnetic moment close to the saturation moment and a sharp magnetization switching; at $\theta = 45°$, it still exhibits a distinct jump but is overall more slanted, indicating that the magnetization process may involve both magnetic domain switching and magnetization rotation. When $\theta = 90°$ ($H \parallel ab$), the hysteresis is markedly slanted and does not reach saturation at 15000 Oe. The apparent coercive fields extracted from these hysteresis are consistently $H_C \approx 5500$ Oe (Figure 2c).

The temperature dependence of the magnetic moment of FeCA was further measured under various external magnetic field strengths and field orientations. Under zero-field-cooled (ZFC) conditions, the ZFC curves exhibit a broad maximum near 31.7 K at 10 Oe and 30.5 K at 100 Oe, while the maximum occur at approximately 15 – 22 K at 1000 Oe, depending on field orientation (Figure 2d-f and Table S1). The shift of peak temperature ($\mathrm{T_{peak}}$) to lower temperatures with increasing field may be related to the restricted motion of magnetic domains: stronger thermal fluctuations are needed to align magnetic domains at lower external magnetic field. A separate, more rapid decrease in magnetic moment occurs at approximately 52 K, which corresponds to the minimum in $dM/dT$ and is defined as a characteristic temperature $\mathrm{T_{ord}}$ (Table S1). This feature appears at a higher temperature than the previously reported value ($T_c \approx 25$ K) for randomly oriented FeCA powders.[37] The $T_c$ of the powder is determined from the maximum of the $\chi T$ curve, which corresponds to a fully magnetized state. In contrast, the $T_{\mathrm{ord}}$ of the oriented crystals reflects the onset of an incompletely saturated initial magnetization state. Because a broad low-temperature maximum prevents the direct extraction of $T_c$ from the $\chi T - T$ curve in oriented crystals, we instead define this initial magnetization state using the extremum of $dM/dT$. Consequently, this structural characteristic temperature $T_{\mathrm{ord}}$ is naturally higher than the fully magnetized $T_c$ of the powder.

## Single-Flake Microscopic Magnetometry: RMCD

To further investigate magnetism at the individual-flake level, we performed RMCD microscopic measurements on a single h-BN-encapsulated FeCA flake in reflection geometry. The magneto-optical response was probed through the difference in reflectance between left- and right-circularly polarized light. The resulting signal is referred to as ΔRMCD.[5,45,46] During the measurements, magnetic field was applied perpendicular to the sample plane. RMCD images were acquired at a wavelength of 633 nm with a lateral spatial resolution of approximately 1 μm. The flake was approximately 5 μm across (Figure 3a, inset) and 58 nm thick (Figure S6).

As shown in Figure 3a, at 2 K the FeCA flake exhibits a distinct RMCD hysteresis loop under perpendicular fields of ±0.8 T. The sign of ΔRMCD signal reverses when the field orientation is reversed, confirming a field-dependent magneto-optical response. The RMCD map acquired at 1 T shows a relatively uniform signal across most of the flake (Figure 3b), while variations near the edges may be influenced by optical effects such as birefringence. RMCD hysteresis was then acquired from the same flake at different temperatures by positioning the laser spot near the center of FeCA flake (Figure 3c). As temperature increases, the hysteresis gradually narrows and the coercive field decreases, indicating that thermal fluctuations facilitate the reversal of magnetic domains. At 70 K, the ΔRMCD response becomes nearly linear to the applied field, and no hysteresis could be resolved within the measurement sensitivity.

The disappearance of RMCD hysteresis near 70 K marks the vanishment of magnetic order in the individual FeCA flake. This ordering temperature ($T_{RMCD} \approx 70$ K) is higher than the $T_c \approx 25$ K previously reported for powder samples[37] and the $T_{ord} \approx 52$ K observed for oriented crystals (Figure 2d-f). Notably, these three values were obtained using different criteria: $T_c$ corresponds to the maximum of the χT curve for powders, $T_{ord}$ the minimum of $dM/dT$ for oriented crystals, and $T_{RMCD}$ the disappearance of local RMCD hysteresis for the individual flake. They therefore need not coincide. In addition, this discrepancy may be related to the sensitivity of RMCD to surface magnetism. Due to intense absorption of the incident laser by FeCA, RMCD likely probes the top few layers of an individual flake. As the oxidation state of chloranilate affects the Curie temperature (Figure S1), the higher $T_{RMCD}$ may indicate higher degree of reduction of the ligand near the surface.

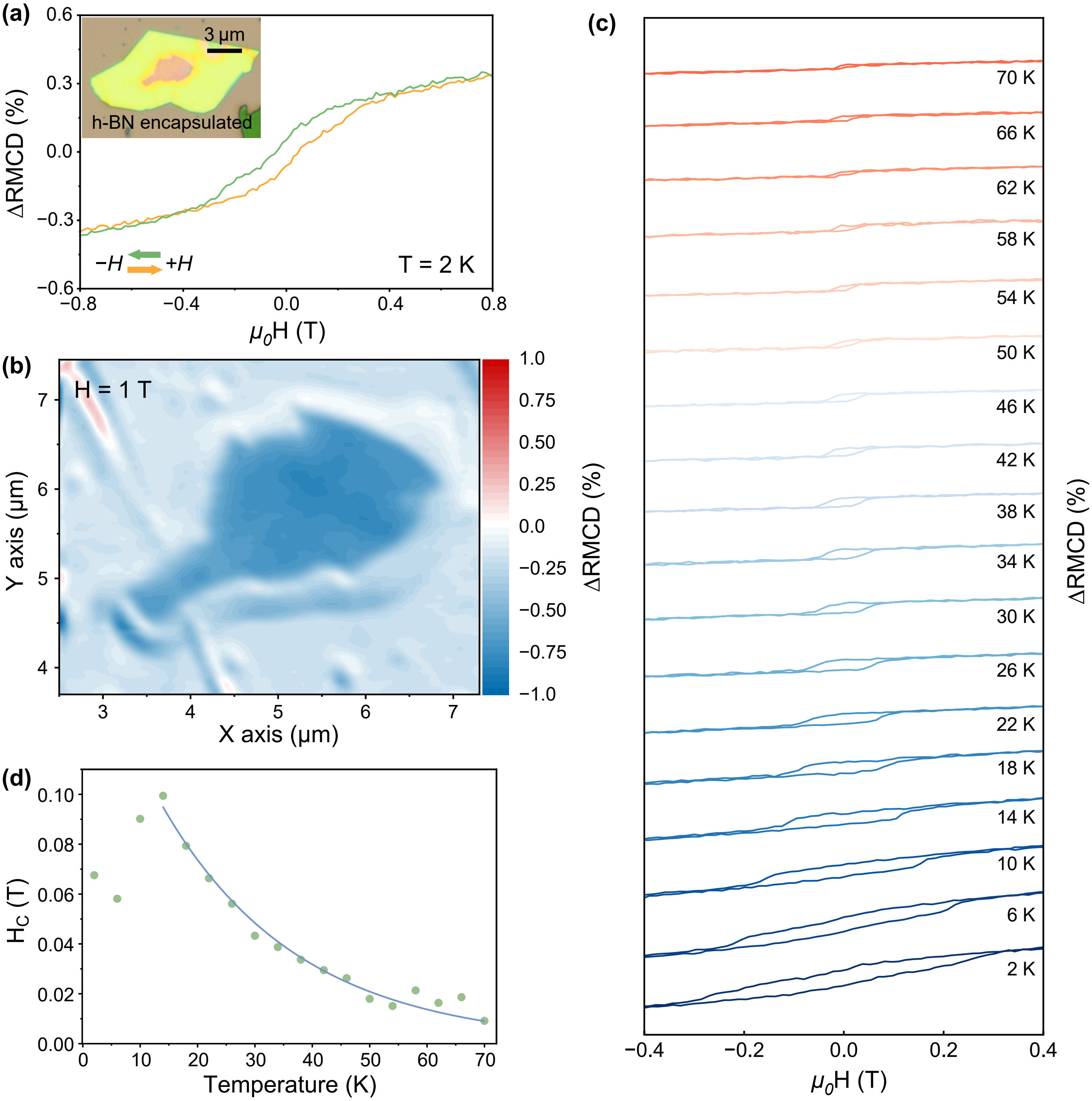

**Figure 3.** RMCD characterization of an h-BN-encapsulated FeCA flake. **(a)** RMCD hysteresis measured at 2 K. Arrows indicate the magnetic-field sweep directions. Inset: optical micrograph of the h-BN-encapsulated FeCA flake. **(b)** Spatial map of the RMCD signal from the same flake at $\mu_0 H$ = 1 T. **(c)** RMCD hysteresis of the same flake measured at temperatures ranging from 2 to 70 K. **(d)** Temperature dependence of the apparent coercive field extracted from the RMCD hysteresis in **(c)**. The blue solid line represents an exponential decay fit to the data from 14 to 70 K; the data points at 2, 6, and 10 K are shown but excluded from the fit.

The apparent coercive field $\mu_0 H_C$ was extracted from the RMCD hysteresis and plotted as a function of temperature in Figure 3d (extraction details in Figure S7). Below 14 K, $H_C$ varies nonmonotonically and reaches a maximum near 14 K. It then gradually decreases with increasing temperature, i.e. a smaller applied field is needed to reverse the magnetization at higher temperature. This behavior is consistent with thermally assisted magnetization reversal. The data from 14 K to 70 K can be described empirically by an exponential decay function:[47,48]

$$H_C = A exp(-\frac{T}{\theta})$$

where $A$ is a pre-factor and $\theta$ is a characteristic temperature describing the rate of coercive-field decay. Setting $\frac{H_C(T+\Delta T_{1/2})}{H_C(T)} = \exp(-\frac{\Delta T_{1/2}}{\theta}) = \frac{1}{2}$ gives $\Delta T_{1/2} = \theta \ln 2 \approx$ 16.5 K. Thus, within the fitted range, the apparent coercive

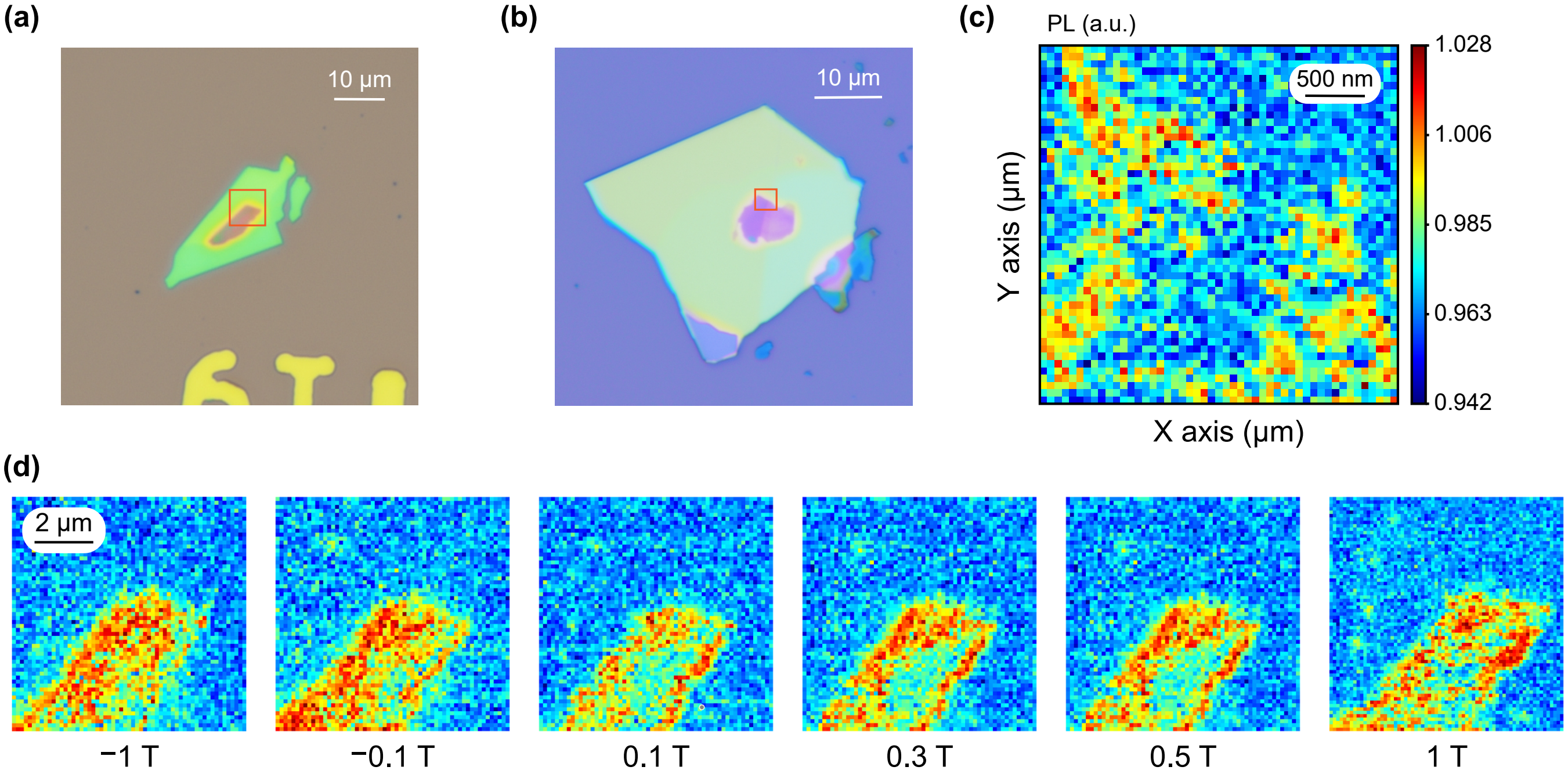

**Figure 4.** SNVM imaging of FeCA flakes. **(a,b)** Optical micrographs of the flakes investigated by SNVM. Red boxes indicate the scanned regions. **(c)** SNVM photoluminescence map of the region marked in **(b)**. **(d)** Field-dependent SNVM images of the region marked in **(a)**, acquired at applied magnetic field of −1, −0.1, 0.1, 0.3, 0.5, and 1 T, from left to right.

field decreases by a factor of two for every 16.5 K increase in temperature.

Between 2 and 10 K, the apparent coercive field varies nonmonotonically and deviates from the extrapolated fit to the data above 14 K. This behavior may indicate a change in the processes governing magnetization reversal. Thermal activation could facilitate domain wall motion at higher temperatures, whereas reduced thermal fluctuations at lower temperatures may increase the influence of defect pinning. Further imaging and theoretical modeling are needed to determine whether enhanced pinning,[47,49] glassy spin dynamics,[36] or other processes account for the low-temperature anomaly and to explain the exponential decay behavior at higher temperatures.

## Single-Flake Nanoscopic Magnetometry: SNVM

To further reveal spatial details of magnetism in an individual FeCA flake, we performed SNVM in iso-B mode at a fixed microwave frequency.[50] The FeCA flake in Figure 4a is 55 nm thick (Figure S6). In iso-B mode, the fluorescence contrast traces contours of the local magnetic field projected along the NV axis rather than providing a quantitative field map.[51] With a spatial resolution better than 100 nm, SNVM could examine local magnetic variations beyond the resolution of optical detection methods. At 10 K under a perpendicular field of 0.1 T, the image reveals spatially varying magnetic contrast across a h-BN-encapsulated FeCA flake (Figure 4b,c), providing a basis for investigating its magnetization state and magnetic domain behavior.[8,52,53]

We then imaged a flake at 10 K while varying the field from −1 T to +1 T (Figure 4d). At −1 T, the external field far exceeds the saturation field (Figure S8), the magnetic contrast is approximately uniform and remains largely unchanged at −0.1 T. When the field reaches +0.1 T, the magnetization distribution exhibits a pronounced non-uniformity, with a higher signal near the edges than in the central region. This inhomogeneous distribution persists until the field reaches +1 T, at which point the contrast becomes uniform again, consistent with completion of magnetic reversal. Together, these images reveal spatially nonuniform magnetic reversal, with the edge regions retaining distinct contrast after the central region has changed. This behavior indicates a higher coercive field near the edges, which may be attributed to enhanced domain wall pinning caused by defects, partial reduction of ligands, or distinct local structures at edges.

# Conclusion

In summary, this work combined SQUID magnetometry, RMCD microscopy, and SNVM techniques to investigate the magnetism of FeCA, a representative ferrimagnetic 2D MOF, across different length scales. SQUID magnetometry quantifies the temperature- and angle-dependent magnetic moment and coercive field of ensemble oriented crystals, unveiling the out-of-plane easy-axis and two-fold angular response. RMCD maps magnetization at micron-scale and shows a temperature-dependent magnetic hysteresis in an individual flake, unveiling higher magnetic ordering temperature that that observed for ensemble oriented crystals. SNVM reveals spatially nonuniform magnetization reversal at nanoscale with the edges displaying higher coercive fields. Together, these results provide complementary evidence for ferrimagnetic ordering and magnetic switching in FeCA. The characteristic temperatures obtained from different samples and measurements vary, and their physical origins warrant further investigation. Future studies using thinner, encapsulated FeCA flakes, variable-temperature magnetic imaging, and theoretical analysis will help clarify these temperature scales and the mechanisms of magnetic anisotropy and switching.

The above multi-scale characterization strategy can also be extended to other 2D magnetic MOF systems, providing a transferable experimental paradigm for studying intrinsic magnetism and interlayer coupling. Furthermore, combined with electrical transport measurements,[37] it would be possible to explore the correlation between magnetotransport behavior and magnetic domain structure, and to examine changes in conductance or Hall response during magnetization switching. Ultimately, such integrated experimental investigations, aided by theoretical modeling and calculations, would establish 2D magnetic MOFs as valuable model systems for exploring low-dimensional magnetism and van der Waals spintronics.[54]

## ASSOCIATED CONTENT

**Supporting Information**. PXRD patterns, Raman spectra, optical micrographs, magnetometry results, atomic force micrographs, RMCD results. This material is available free of charge via the Internet at http://pubs.acs.org.

## AUTHOR INFORMATION

### Corresponding Author

Lei Sun: sunlei@westlake.edu.cn
Naizhou Wang: wangnaizhou@westlake.edu.cn

### Funding Sources

This work is supported by the Zhejiang Provincial Natural Science Foundation of China (XHD23B0301). N.Z.W. was supported by the National Natural Science Foundation of China (Grant Nos. 12574057 and 12550405), the National Key Research and Development Program of China (Grant No. 2025YFH0101904), and the Scientific Research Project of Westlake University (No. WU2025B015).

### Notes

The authors declare no competing financial interest.

## ACKNOWLEDGMENT

This work is supported by the Zhejiang Provincial Natural Science Foundation of China (XHD23B0301). N.Z.W. was supported by the National Natural Science Foundation of China (Grant Nos. 12574057 and 12550405), the National Key Research and Development Program of China (Grant No. 2025YFH0101904), and the Scientific Research Project of Westlake University (No. WU2025B015). We acknowledge Instrumentation and Service Center for Molecular Sciences and Instrumentation and Service Center for Physical Sciences at Westlake University as well as Westlake Center for Micro/Nano Fabrication for the facility support and technical assistance. H.S. thanks Dr. Chao Zhang for assistance with the magnetic measurements as well as Aomei Tong and Shuai Meng from CIQTEK for technical support of the SNVM measurements. L.S. thanks Dr. Yiran Wang for helpful discussions.